\documentclass[acmsmall]{acmart}

\usepackage[english]{babel}
\usepackage{blindtext}

\renewcommand\footnotetextcopyrightpermission[1]{} 
\setcopyright{none}

\acmDOI{}

\acmISBN{}

\acmJournal{POMACS}

\acmPrice{}

\usepackage{amsmath}

\usepackage{subcaption}
\usepackage{graphicx}
\usepackage{multirow}
\usepackage{hhline}
\usepackage{xspace}
\usepackage{xpatch}
\usepackage{cleveref}
\usepackage[suppress]{color-edits}
\usepackage{zref-totpages}
\usepackage{booktabs}
\usepackage{threeparttable}
\usepackage{tabularx}
\usepackage{makecell} 
\usepackage{placeins}
\usepackage{needspace}
\usepackage{wrapfig}

\makeatletter
\AtBeginDocument{%
  \apptocmd{\ps@firstpagestyle}{\fancyfoot{}}{}{}%
  \fancyfoot{}%
}
\makeatother

\addauthor[Daniel]{da}{orange}
\addauthor[Tegan]{tew}{blue}
\addauthor[Nitika]{ns}{violet}
\definecolor{KetingPurple}{RGB}{128,0,128}
\addauthor[Keting]{kt}{KetingPurple}

\newcommand{\unsure}[1]{#1}

\begin{document}

\title{Obliviousness is Bliss}

\author{Keting Chen}
\affiliation{
 \institution{Cornell University}
 \city{Ithaca}
 \state{New York}
 \country{USA}
}

\author{Nitika Saran}
\affiliation{
 \institution{Cornell University}
 \city{Ithaca}
 \state{New York}
 \country{USA}
}

\author{Yunxi Shen}
\affiliation{
 \institution{Cornell University}
 \city{Ithaca}
 \state{New York}
 \country{USA}
}

\author{Daniel Amir}
\affiliation{
 \institution{Technion}
 \country{Israel}
}

\author{Tegan Wilson}
\affiliation{
 \institution{Northeastern University}
 \country{USA}
}

\author{Robert Kleinberg}
\affiliation{
 \institution{Cornell University}
 \city{Ithaca}
 \state{New York}
 \country{USA}
}

\author{Vishal Shrivastav}
\affiliation{
 \institution{Purdue University}
 \city{West Lafayette}
 \state{Indiana}
 \country{USA}
}

\author{Hakim Weatherspoon}
\affiliation{
 \institution{Cornell University}
 \city{Ithaca}
 \state{New York}
 \country{USA}
}

\renewcommand{\shortauthors}{Chen et al.}

\begin{abstract}
As AI models scale to nearly trillions of parameters, distributed training has become increasingly communication-bound, requiring terabits of bandwidth per accelerator.
Circuit-switching has emerged as a cost-feasible way to meet these bandwidth demands,
especially since AI training induces predictable traffic.
Existing circuit-switched designs therefore configure circuits to match the workload, but are constrained by the number of circuits available at each accelerator, requiring significant optimization overhead.

We take the opposite position, presenting the first systematic evaluation of
\emph{oblivious reconfigurable networks} (ORNs) -- which cycle through a
fixed, workload-independent circuit schedule -- for modern training workloads. Using
packet-level simulations of training for several recent models, we show that a round-robin circuit schedule with two-hop Valiant load balancing matches or outperforms workload-optimized designs. 
Despite being completely oblivious to traffic, this design improves cost efficiency over both traditional packet-switched and existing circuit-switched network designs. We base our evaluations on a
practically demonstrated circuit reconfiguration delay of microseconds,
showing that a simple, oblivious reconfigurable network can provide an efficient and deployable alternative to complex workload-tailored designs.
We develop a performance model explaining our results, highlighting key advantages and bottlenecks compared to existing designs.

\end{abstract}

\maketitle

\section{Introduction}

Artificial intelligence (AI) has emerged as the dominant workload in datacenters,
driven largely by the rapidly increasing significance of large language models (LLMs). 
Larger AI models with more parameters are generally more capable, with the latest public models
reaching hundreds of billions of parameters and proprietary models rumored to
have trillions~\cite{brown2020language,touvron2023llama,gpt4leak}. Training these
massive models requires a distributed process across thousands of accelerators
that periodically exchange huge volumes of data. With packet-switching speeds
plateauing, networking has emerged as one of the biggest bottlenecks to scaling
this computation~\cite{jiang2024megascale,chowdhery2022palm}.


Circuit switching has received considerable interest as a cost-feasible alternative to traditional Clos-based packet-switched networks in AI training clusters.
By avoiding expensive, power-hungry switching transistors, circuit-switched networks
can scale to the ever-growing bandwidth requirements for AI without being constrained by Moore's law.
These \textit{reconfigurable} networks, further enable a dynamic network topology,
that can be optimized to a given training job as it runs over days or weeks.
For most AI models, since each training iteration is identical, the induced traffic pattern is predictable, thereby making demand-aware circuit switching attractive. 
In practice, however, each accelerator in a large training job must communicate with many others over the course of an iteration, and hardware constraints limit the number of circuits it can hold at once. Several existing works navigate this limit by co-optimizing a static circuit topology with the job's parallelization strategy, but this produces a complex search space that is intractable to reason about at scale~\cite{uw,topoopt}, often requiring hours of offline
search. Some other works propose reacting to the changing traffic demands to reconfigure circuits \emph{within} an iteration, but require frequent network-wide synchronization overhead~\cite{addanki2025light,opus}.

A different line of research on \emph{Oblivious Reconfigurable Networks} (ORNs) sidesteps demand-optimization entirely \cite{shoal,rotornet,sirius,stoc2022,shale,opera}.
Rather than fitting circuits to predicted demand, ORNs implement a pre-determined schedule of circuits that the network synchronously cycles through, regardless of traffic demand. 
These designs target uniform all-to-all connectivity and use oblivious routing
to support arbitrary workloads.
This paradigm was originally designed for general-purpose cloud workloads, where flows arrive
in unpredictable bursts, and may at first thought seem suboptimal for AI training, since ORNs make no use
of the predictable demand information in these workloads. 
ORNs, however, satisfy the primary requirement for AI workloads: high-bandwidth, network-wide connectivity at low cost. 
The large transfers that dominate training traffic also leave ample tolerance for
circuit reconfiguration delay, which has been demonstrated to be within micro- or nanoseconds~\cite{sirius,rotornet}. 
It is surprising, then, that this paradigm has not yet been
evaluated for these workloads.
In this paper, we therefore evaluate:
\emph{Can reconfigurable networks improve the cost-performance scaling for AI training over
packet switching, while maintaining the simplicity of a demand-oblivious network?}


We present the first systematic evaluation of oblivious reconfigurable networks as a scale-out network design for AI training workloads. 
We simulate an oblivious round-robin circuit schedule with a 10$\mu$s circuit reconfiguration delay,
consistent with existing circuit switch designs built from commodity components~\cite{impl_rotornet}. 
Our results show that this simple ORN design performs as well or better that existing demand-aware circuit-switched designs, while also reducing cost and eliminating demand adaptation. 
In particular, we evaluate two recent demand-aware baselines: MixNet~\cite{mixnet} and TopoOpt~\cite{topoopt}.
The ORN is up to 1.63$\times$ faster than MixNet and on par with TopoOpt, while delivering up to 2.9$\times$ higher cost efficiency than MixNet and 1.33$\times$ higher than TopoOpt. ORN shows performance comparable to non-blocking Fat-tree in most cases, with worst-case slowdown below 28\%, while up to 5.5$\times$ higher cost efficiency. \ktedit{We further evaluate how circuit reconfiguration delay, workload compute--communication ratio, and accelerator failures affect ORN performance. Failing 1\%--10\% of accelerators lowers training throughput by 16\%--32\%, while adding 10\% redundant capacity adds 9.4\% to network cost. Finally, we develop an analytical performance model that explains how two-hop load balancing spreads skewed traffic and how relay tax and contention affect performance.} We use these insights to explore a hybrid circuit schedule that dedicates sub-schedules to some parallelization dimensions, which tolerates higher reconfiguration delays but does not always outperform the ORN.


We plan to publicly release simulation code for our evaluation.

\section{AI Training Workload Characteristics}
\label{sec:workload}

\begin{figure*}[t]
    \centering
    \begin{tabular}{cc}
        \raisebox{0.22\height}{\includegraphics[width=0.5\textwidth]{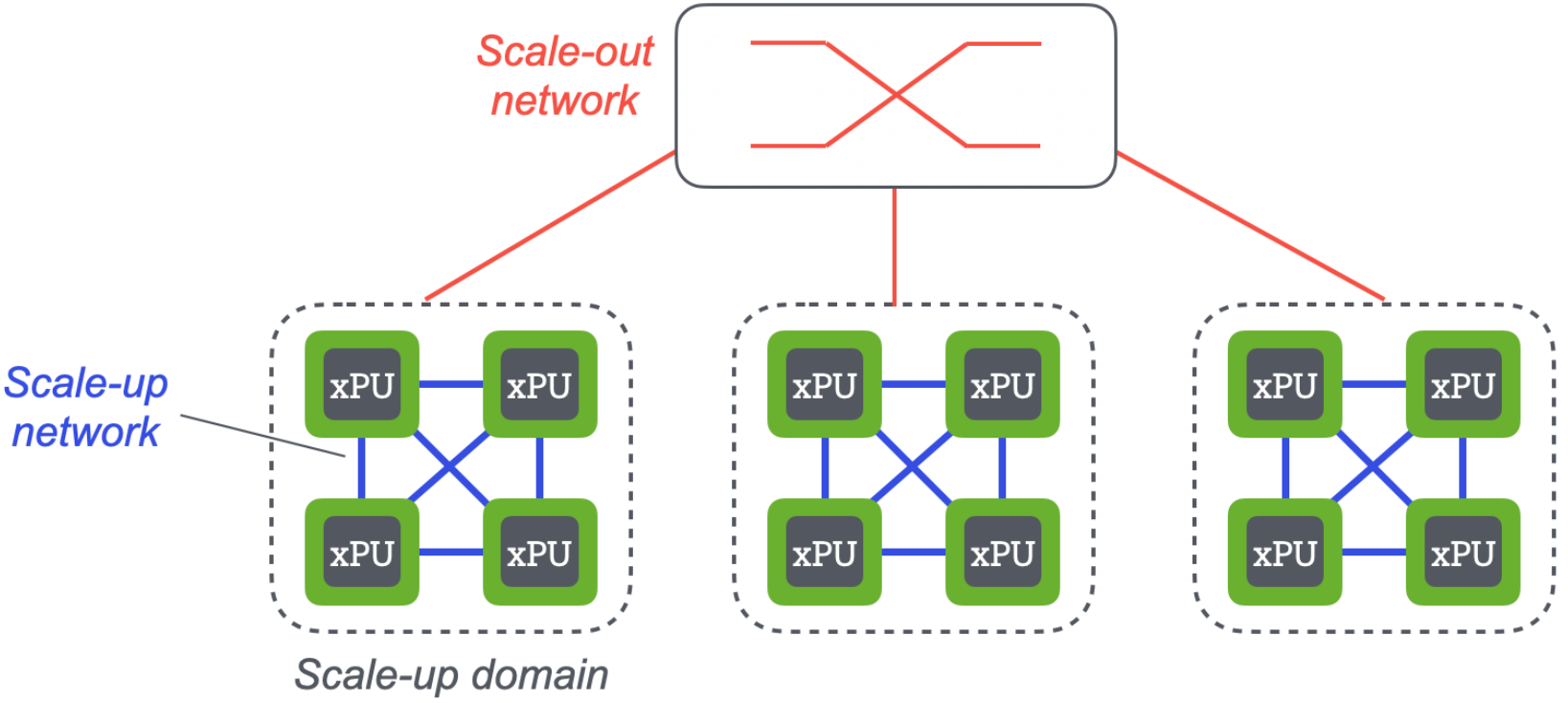}}
        & \includegraphics[width=0.32\textwidth]{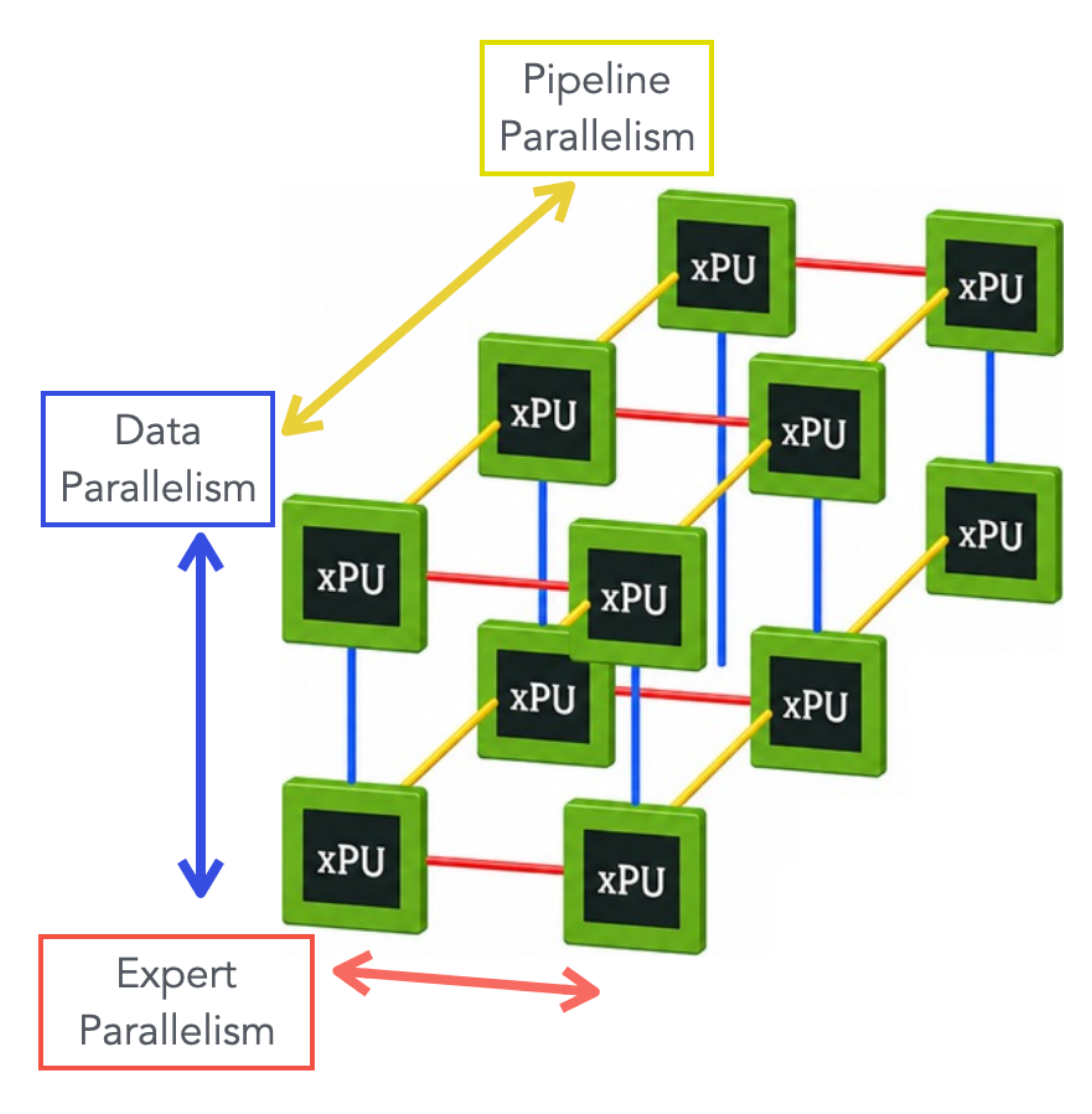} \\
        (a) & (b)
    \end{tabular}
    \caption{(a) Typical network setup for an AI training cluster, with the scale-up fabric connecting accelerators (xPUs) within a scale-up domain, and a scale-out fabric connecting scale-up domains. We evaluate ORNs for the scale-out fabric. (b) An example training job using three forms of parallelism to split computation across accelerators.}
    \label{fig:workload_figs}
\end{figure*}

Training an AI model involves repeated iterations of identical computation to learn model parameters.
Large-scale training jobs distribute this computation across thousands of accelerators, such as Graphics Processing Units (GPUs) and Tensor Processing Units (TPUs), collectively referred to as \textit{x}PUs. 
These accelerators exchange huge volumes of data in each iteration, typically requiring terabits of bandwidth per xPU.
To avoid network contention, AI workloads above a certain scale are deployed in isolation on training clusters \cite{gangidi2024rdma,msft_future_ai,qian2024alibaba}, and run for several weeks or months.
We focus on large-scale isolated deployments, since network performance and cost-scaling are primarily a bottleneck at this scale.
As illustrated in \Cref{fig:workload_figs} (a), accelerators are usually packaged in scale-up domains, with typically a few tens of xPUs per domain. Each scale-up domain is connected using a high-bandwidth scale-up network, such as NVIDIA's NVLink \cite{nvswitch}. A separate scale-out network connects xPUs across scale-up domains. We evaluate designs for this scale-out network.

Traffic for AI training is dominated by large throughput-bound transfers,
that follow directly from how a training job is parallelized across accelerators. 
Rather than relying on a single form of parallelism, modern training jobs combine several, each partitioning either the input data or the model computation itself across accelerators. 
Depending on how it partitions the job, each form induces its own pattern of point-to-point or collective communication among the accelerators involved~\cite{pll_paradigms}.
The four most commonly used forms of parallelism are described as follows.
\textbf{Data parallelism (DP)} replicates the model computation across accelerators, with each accelerator processing a different shard of training data. 
It requires periodically synchronizing state across the data-parallel group through AllReduce operations~\cite{deepspeed}. 
\textbf{Pipeline parallelism (PP)} partitions the model itself into sequential stages, each assigned to a different accelerator (or group of accelerators). Accelerators communicate only with the adjacent stages in the pipeline through point-to-point transfers.
\textbf{Tensor parallelism (TP)} instead partitions individual tensor multiplication operations across accelerators, requiring communication within the tensor-parallel group to reassemble intermediate results before subsequent operations can proceed~\cite{megatron}.  
TP is essential for large language models (LLMs) where tensor multiplication may exceed the memory capacity of a single GPU, but it introduces frequent high-volume inter-device communication via AllReduce and AllGather collectives.

\begin{figure}[t]
  \begin{minipage}[t]{0.38\linewidth}
    \parbox[c][3.4cm][c]{\linewidth}{\centering\includegraphics[width=\linewidth]{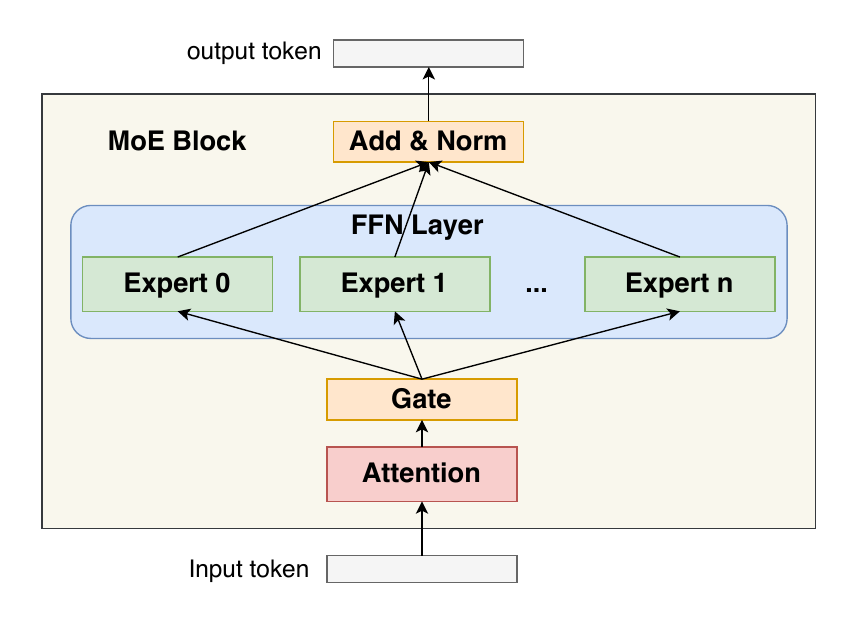}}
    \caption{\it An MoE block with n Experts composing the FFN layer.}
    \label{fig:moe_block}
  \end{minipage}\hfill
  \begin{minipage}[t]{0.58\linewidth}
    \parbox[c][3.4cm][c]{\linewidth}{\centering
    \begin{tabular}{cc}
      \raisebox{-0.5\height}{\includegraphics[width=0.38\linewidth]{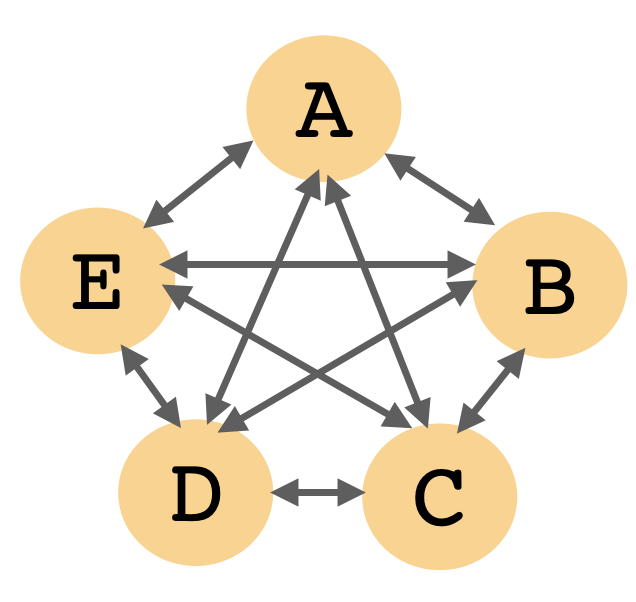}}
      &
      \raisebox{-0.5\height}{\resizebox{0.48\linewidth}{!}{%
        \begin{tabular}{cc|c|c|c|c|c|}
            &\multicolumn{1}{c}{}&\multicolumn{5}{c}{Node}\\
            &\multicolumn{1}{c}{}&\multicolumn{1}{c}{A}&\multicolumn{1}{c}{B}&\multicolumn{1}{c}{C}&
                                \multicolumn{1}{c}{D}&\multicolumn{1}{c}{E} \\
            \cline{3-7}
            \multirow{4}{*}{\rotatebox[origin=c]{90}{Timeslot}}
            & 1 & B & C & D & E & A \\
            \cline{3-7}
            & 2 & C & D & E & A & B \\
            \cline{3-7}
            & 3 & D & E & A & B & C \\
            \cline{3-7}
            & 4 & E & A & B & C & D \\
            \cline{3-7}
        \end{tabular}%
      }}
    \end{tabular}}
    \caption{\it An oblivious reconfigurable network for 5 nodes, with a round-robin connection schedule.
      Over one cycle of $n-1$ timeslots, each node establishes a direct circuit to every other node
      exactly once.}
    \label{fig:rr_schedule}
  \end{minipage}
\end{figure}

Mixture-of-Experts (MoE) models consist of several parallel computational functions called \emph{experts},
arranged in sequential MoE blocks ~\cite{moe}. 
As shown in ~\Cref{fig:moe_block}, each MoE block consists of an attention layer, a gating unit, and a set of parallel experts composing the Feed Forward Network (FFN) layer. 
For each input $x$ to a block, a \emph{gating function} selects the most relevant experts,
and the output is the weighted sum of the activated experts' outputs.
This computation-based routing is the key to MoE's sparse architecture,
which scales model size without a linear increase in compute.
\textbf{Expert parallelism (EP)} in MoE models assigns different experts to different accelerators, 
dispatching intermediate states and collecting expert outputs via AllToAll communication primitives.
Because the subset of experts activated is input-dependent,
this AllToAll is non-uniform and non-deterministic across iterations. 
Production measurements report that the frequency of activation for each expert varies
significantly between iterations~\cite{deepseek,mixnet}.
As training progresses, per-expert load variability decreases,
and total AllToAll traffic volumes stabilize, but the
traffic remains sparse and non-uniform, with heavy communication only between a
few xPU pairs.

The parallelization strategy for a given model and cluster determines training efficiency, and is either hand-picked by experts or automatically optimized by training frameworks \cite{flexflow}.
Each kind of parallelism employed by a training job forms a \emph{dimension} of parallelization, with a
\emph{degree} specifying the number of parallel processes along it; the product of
degrees across dimensions is the total accelerator count. 
For instance, \Cref{fig:workload_figs} (b) shows a job with three dimensions of parallelism.
Accelerators along each dimension form a collective communication group for that dimension, and
several collective or point-to-point operations may run for each group during an iteration.
So each accelerator participates in a number of distinct communication groups.
The traffic a collective induces depends on the collective algorithm used.
These algorithms are defined in terms of synchronous \emph{rounds}: each round
consists of several flows between participating nodes, all of which must complete
before the next round begins. 

Since the model architecture, parallelization strategy, and collective algorithms
are known a priori for a training job, and remain stable throughout the job, 
all traffic generated by training is predictable, except for AllToAll traffic for expert parallelism,
which is input-dependent as described earlier. 
Dense (non-MoE) model training workloads are thus completely predictable,
while MoE workloads are partially unpredictable.
Although the traffic demands are predictable, these demands arrive at variable times within an iteration,
since preceding task execution times vary. For each accelerator, communication for different
groups may also overlap with each other and with computation.

\section{Reconfigurable Network Designs}
\label{sec:bgd-orn}

Most datacenter networks today, including training clusters, follow the
Clos-based design paradigm, arranging electrical packet switches in a hierarchy,
so that the fabric functions as a single switch connecting all nodes in the cluster.
For much of the last two decades this design remained cost-effective as the network scaled,
since packet-switching speeds grew at roughly the same rate as bandwidth demand.
With modern AI workloads, however, the growth in bandwidth demand has skyrocketed,
severely outpacing the growth in packet-switching capacities.
Scaling the Clos-based paradigm has therefore become cost- and power-prohibitive, and
is likely to be infeasible for future demands~\cite{99Flops}.
This scaling is further threatened by the end of Moore's law, represents a fundamental bottleneck for packet-switched network designs.

Reconfigurable networking addresses this bottleneck by replacing packet
switches with optical circuit switches (OCSes). An OCS avoids electronic switching
hardware entirely, directing light from an input port to an output port with no
per-packet processing. Because the switch interior is passive, OCSes dramatically
reduce per-bit cost and power, and the network can scale to higher line rates
without a corresponding cost increase. Production deployments of circuit switching
report significant reductions in capital and operational expenditure,
and management complexity~\cite{jupiterE,lightwave-fabrics}.

Reconfigurable networks have become especially relevant for AI workloads, due to their
high bandwidth requirements, and the predictable traffic patterns described in the previous section.
This predictability in demand naturally lends itself to demand-aware circuit switching.
\ktedit{For workloads with predictable, repetitive communication patterns, approaches such as TopoOpt~\cite{topoopt} use \textbf{one-shot configuration}: circuits are optimized once before training and remain fixed throughout the job.
These designs are limited by each node's degree---the number of simultaneous circuits available at each accelerator.}
This limited degree makes it difficult to support communication across all parallelism dimensions
effectively. 
As a result, one-shot configuration often requires co-optimization of circuit topology and
parallelization strategy. But this requires reasoning about a large and complex search space, and may take several hours per training job \cite{topoopt, uw}.
\ktedit{For Mixture of Experts (MoE) workloads that induce varying EP traffic, MixNet~\cite{mixnet} uses a \textbf{hybrid} approach: it adapts optical circuits during training to match changing EP traffic, but still requires an electrical packet-switched (EPS) network for DP and PP, limiting the cost savings from circuit switching.}
\ktedit{Other demand-aware designs} continuously adapt to the different communication tasks during each training iteration~\cite{addanki2025light, opus}, but this imposes frequent reconfiguration overhead.


A key underlying challenge with these approaches is the reconfiguration timescale.
Commercially available OCSes reconfigure circuits on the order of milliseconds,
which forces the circuits at each node to remain fixed for long periods and makes
low latency between all communicating pairs difficult.
Recent advancements in circuit switching technology, however, allow circuit reconfiguration
at microsecond or nanosecond timescales~\cite{sirius,impl_rotornet}. 
With these \emph{fast circuit switches}, the network can implement a
\emph{circuit schedule}: a sequence of fixed-length \textit{timeslots}, such that in each timeslot,
each node has a circuit to a single other node.
Faster reconfiguration allows each node to time-share its ports across many destinations per cycle,
effectively scaling per-node degree. 



The dominant design paradigm for fast circuit-switched networks is the
\emph{oblivious reconfigurable network} (ORN). An ORN uses a fixed,
demand-independent circuit schedule: the same schedule runs regardless of the
current traffic pattern, avoiding demand-estimation overhead and maintaining the
simplicity of uniform all-to-all connectivity. Several ORN designs use a round-robin
circuit schedule, illustrated in \Cref{fig:rr_schedule}, in which each node connects to every other node exactly once per
cycle, providing an abstraction equivalent to a static fully-connected topology~\cite{sirius,rotornet,shoal}. 
Because ORNs use only fast circuit switches throughout the fabric, they extend the cost
advantages of circuit switching to datacenter scale.

\begin{figure*}[t]
    \includegraphics[width=\textwidth]{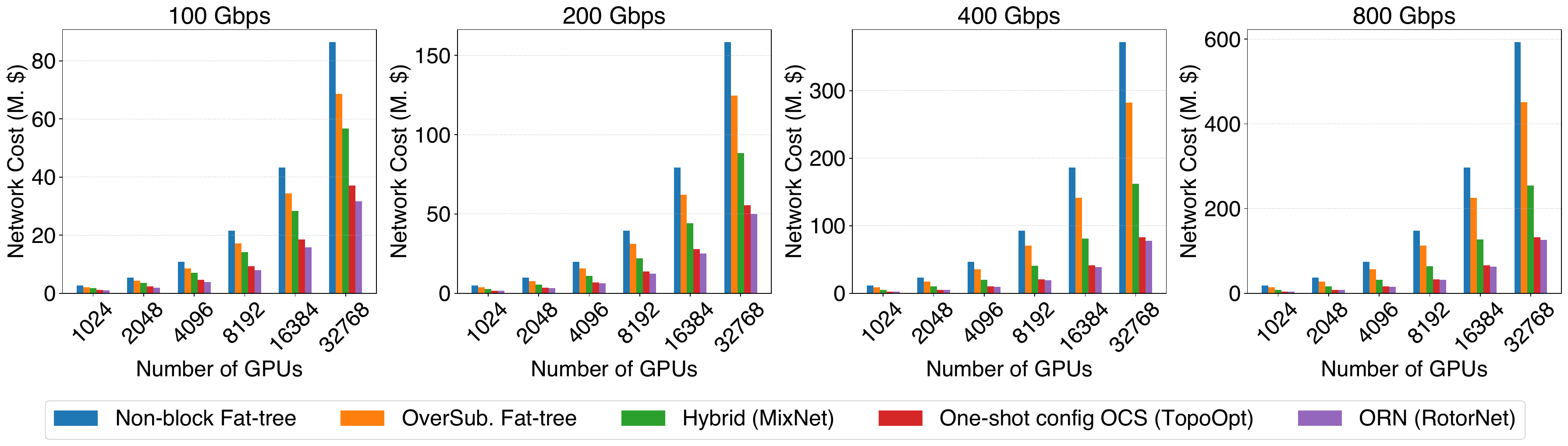}
    \caption{
        \it
        Network cost across link bandwidths and cluster sizes for ORNs, compared with packet-switched Fat-trees, hybrid packet- and circuit-switching in MixNet, and one-shot static circuit configuration in TopoOpt.
    }
    \label{fig:network_cost}
\end{figure*}

We compare the cost of four systems: Fat-tree EPS: non-blocking and 4:1 oversubscription ratio Fat-trees built from electrical packet switches; TopoOpt \cite{topoopt} uses statically optimized optical circuits per job; MixNet: A hybrid of a packet-switched Fat-tree and \ktedit{optical circuits reconfigured during training for EP traffic}; and finally an oblivious reconfigurable network using microsecond-scale circuit switches throughout the fabric, assuming the hardware setup of RotorNet\cite{rotornet}.
Figure~\ref{fig:network_cost} shows network cost as a function of link bandwidth (100-800 Gbps) and cluster scale (1024 to 32,768 GPUs). The cost model follows prior work~\cite{mixnet} and assumes 8 GPUs per server; detailed component costs are in \Cref{sec:cost-model}.
Because the per-port cost of optical circuit switches remains largely constant as link speeds increase, TopoOpt and RotorNet scale significantly better than designs relying on electrical packet switches, 
where per-port transceiver cost grows rapidly with link bandwidth.
At 800 Gbps and 32,768 GPUs, RotorNet reduces total network cost by 78.7\% compared to a non-blocking Fat-tree and by 50.3\% compared to MixNet. Overall, the OCS-based design consistently offers the lowest cost at scale under different link bandwidths.

\section{An ORN Design for AI Training}
\label{sec:design}
\label{sec:orn-approach-detail}

Prior work has proposed many ORN designs, which differ in their circuit
schedules, routing, congestion control, and target
workloads~\cite{rotornet,opera,sirius,shoal,shale,stoc2022}. This section
describes the design choices we make for an ORN that serves AI training, and
justifies each one. Our goal is to determine whether an ORN can match the
performance of packet-switched and demand-aware alternatives on AI workloads
even though it ignores the predictability that sets these workloads apart. We
therefore choose the simplest design suited to AI training traffic and avoid
workload-specific optimizations. We do not consider general-purpose datacenter
workloads, whose bursty, latency-sensitive traffic imposes different
requirements.



\textbf{No Parallelization Co-design.}
Several demand-aware designs co-optimize the network topology with the job's
parallelization strategy~\cite{topoopt,uw}. An ORN needs no such co-design:
it provides uniform connectivity between all nodes, so it can run the
parallelization strategy that is best for a non-blocking electrical
packet-switched (EPS) network. Parallelization strategies are typically either
expert-designed or automatically generated (\Cref{sec:workload}), and we
evaluate the ORN in both settings. Large MoE models typically use
expert-designed, hierarchical strategies, whose communication is dominated by
the non-uniform expert-parallel AllToAll traffic described in
\Cref{sec:workload}. For smaller dense models, we generate strategies with
FlexFlow's search~\cite{flexflow}; their communication is dominated by
AllReduce operations across all nodes. In both cases, the ORN runs the same
strategy as the packet-switched baselines, which isolates the effect of the
network design itself.

\textbf{Circuit Schedule and Routing.}
Since AI training traffic is dominated by large transfers and contains few
short, latency-sensitive flows, we target the throughput-optimal point of the
ORN design space~\cite{stoc2022}, rather than designs that add indirect hops to
reduce short-flow latency~\cite{opera,shale}. This design uses a simple
round-robin schedule that connects every pair of nodes once per cycle, and
routes all traffic, including point-to-point and collective traffic, with
two-hop Valiant Load Balancing (VLB). We refer to it as the \emph{single
round-robin design} (SRRD). Under two-hop VLB, the source node sends each
message to its next available neighbor, which acts as a random intermediate
node and relays the message to its destination on the second hop.

\textbf{Congestion Control.}
To balance load effectively in practice, we use hop-by-hop congestion control
similar to that of other ORN designs~\cite{shale,shoal,sirius}. In each
timeslot of the schedule, each node sends a fixed-size \emph{cell} to its
designated neighbor for that timeslot. To bound queueing at intermediate nodes,
each source node maintains \emph{tokens} that grant permission to route a cell
via a given intermediate node. For source $i$ sending to destination $j$ via
intermediate node $k$, node $i$ holds $T$ tokens for each $(j,k)$ pair and
spends one for each cell it sends along the path $i \rightarrow k \rightarrow
j$. \unsure{Once the intermediate node forwards the cell along the second hop,
it notifies $i$ by piggybacking header information on the next cell it sends
to $i$, allowing $i$ to replenish the token.} Cells may always be forwarded to
their destination without a token. In each timeslot, a node first forwards any
relay traffic queued for its current neighbor; if there is none, it sends a
cell from one of its own active flows that holds a token for that neighbor,
choosing among such flows in round-robin order. As a result, each queue at an intermediate
node holds at most $T$ cells from any one source, and has length at most
$T(N-2)$ in a network of $N$ nodes. This backpressure forces sources to spread
their traffic evenly across intermediate nodes.

\textbf{Collective Algorithms.}
We use ring-based algorithms for all collectives except AllToAll, which is sent
as point-to-point traffic over VLB. Ring algorithms induce a permutation
traffic matrix between nodes, which suits two-hop routing well: because each
source sends to exactly one destination, any queue at an intermediate node
toward a given destination contains cells from only a single source. Together
with the congestion control above, this yields near-perfect load balancing and
little queueing.

\textbf{Failure Handling.}
\label{sec:design-failure}
To tolerate GPU and NIC failures, we provision a small pool of redundant GPUs,
similar to NVL72~\cite{nvl72}. When a GPU fails, training is paused globally to
avoid inconsistent collective states, and the failed GPU's state is restored
onto a standby GPU from the latest checkpoint. Because the ORN follows a
predefined schedule, the failure also invalidates the current schedule. The
control plane therefore computes an updated schedule that replaces the failed
endpoint with the standby GPU and distributes it to all nodes; communication
contexts are then reinitialized and training resumes.
One consequence of this remapping is that the standby GPU lacks the
intra-server NVSwitch connectivity of the GPU it replaces. All communication
involving it, including tensor-parallel traffic, must therefore traverse the
ORN, which increases both latency and network load. \Cref{sec:eval} quantifies
this overhead.

\section{Evaluation} \label{sec:eval}

We use packet-level simulations of training iterations to evaluate whether the single round-robin ORN matches state-of-the-art network designs for large-scale AI models, how much training throughput it delivers per dollar of network cost, how circuit reconfiguration delay, model architecture, and compute-to-communication ratio affect this comparison, and how resilient it is to failures. \Cref{sec:eval-setup} describes the simulation setup, and \Cref{sec:eval-metrics} defines our evaluation metrics. We then evaluate training performance for MoE and dense DNN workloads, followed by cost efficiency and the impact of reconfiguration delay, compute-to-communication ratio, and failures.

\subsection{Evaluation Setup}
\label{sec:eval-setup}

We consider a training cluster with 128 servers and 8 GPUs per server, for a total of 1024 GPUs. GPUs within each server form a scale-up domain and are fully connected using an NVSwitch fabric~\cite{nvswitch}, with a 600~GB/s line rate per GPU. Since our evaluation concerns the scale-out network connecting these servers, each server represents a network node in our simulations. Each node has 8 scale-out NICs, one per GPU, each connecting to one of 8 links of 100--800~Gbps. Unless stated otherwise, GPUs share all of the server's scale-out ports, either via the host CPU or by relaying traffic within the scale-up domain~\cite{fuselink}. As in prior work~\cite{topoopt,mixnet}, we assume ideal contention-free communication within the scale-up domain for all systems; modeling these delays would slightly increase communication times for every design, so our approach preserves an apples-to-apples comparison. We assume a propagation delay of 1\,$\mu$s to simulate a datacenter-scale training cluster~\cite{sirius,opera}.

\textbf{Simulators.}
We use a custom timeslot-level simulator for the ORN, modified from Shale's open-source simulator~\cite{shale}, that models a round-robin circuit schedule, hop-by-hop token-based congestion control, and per-cell forwarding at timeslot granularity. For packet-switched and demand-aware baselines, we use the packet-level simulator htsim~\cite{htsim} and MixNet's extension of htsim~\cite{impl_mixnet}, respectively. We use a reconfiguration delay of 10\,$\mu$s unless stated otherwise, which is achievable using existing fast circuit-switched hardware~\cite{rotornet,impl_rotornet}. Each physical timeslot consists of a reconfiguration period followed by a transmission window ten times as long. Following existing fast circuit-switched designs~\cite{sirius,opera,shale}, we pipeline the circuit schedule across the eight parallel lanes at each node, so a new timeslot starts every $11/8$ reconfiguration delays, or every 13.75\,$\mu$s for a 10\,$\mu$s reconfiguration delay.

\textbf{Workloads.}
We simulate a single training iteration of each model, running in isolation on the cluster. Following prior work~\cite{mixnet,topoopt}, we generate each workload as a directed acyclic graph (DAG) of compute and communication tasks using MixNet's publicly available tool~\cite{impl_mixnet}, which embeds compute times measured on the NVIDIA A100 40G GPU~\cite{a100} and, for MoE models, generates AllToAll traffic according to the model architecture rather than assuming uniform transfer sizes~\cite{mixnet}. The simulators execute the DAG, simulating only the communication tasks.

We evaluate four state-of-the-art MoE models: Mixtral-8$\times$22B~\cite{mixtral}, Llama4 Scout~\cite{llama4}, Qwen3 235B~\cite{qwen3}, and DeepSeek-v3~\cite{deepseek}. \Cref{tab:moe_configs} summarizes each model's architecture and its training configuration on our cluster. All four models are based on the transformer architecture~\cite{transformer_overview} and execute a sequence of identical blocks. Because every block induces identical communication, we simulate only one quarter of the blocks for Qwen3 (24 of 94) and DeepSeek-v3 (16 of 61), which does not change the relative performance of the evaluated networks. For MoE models, the majority of traffic demand comes from AllToAll collectives for EP.

\begin{table}[t]
    \centering
    \begin{tabular}{l *{4}{>{\centering\arraybackslash}p{1.6cm}}}
    \toprule
    \textbf{Models} &
    \makecell{\textbf{Mixtral}} &
    \makecell{\textbf{Llama4}} &
    \makecell{\textbf{Qwen3}} &
    \makecell{\textbf{DeepSeek}} \\
    \midrule
    Parameters            & 141B & 109B & 235B & 685B \\
    EP degree             & 8    & 16   & 32   & 64   \\
    TP degree             & 8    & 4    & 2    & 1    \\
    PP degree             & 8    & 4    & 8    & 16   \\
    DP degree             & 2    & 4    & 2    & 1    \\
    Sequence len.         & 4096 & 4096 & 4096 & 4096 \\
    Micro-batch size      & 8    & 8    & 8    & 8    \\
    \bottomrule
    \end{tabular}
    \caption{\it MoE models evaluated, with their total number of parameters and training configuration on our 1024-GPU cluster: the degree of each form of parallelism, whose product equals the 1024 GPUs used, the sequence length in tokens, and the micro-batch size in samples.}
    \label{tab:moe_configs}
\end{table}

We also evaluate four smaller dense DNN models. Unlike MoE models, these dense models activate all of their parameters for every input, and therefore generate no AllToAll traffic. Deep Learning Recommendation Model (DLRM)~\cite{dlrm} and Neural Collaborative Filtering (NCF)~\cite{ncf} are recommendation models, BERT~\cite{bert} is an earlier language model, and VGG~\cite{vgg} is a deep convolutional neural network. To stress both computation and communication, we use larger per-GPU batch sizes than TopoOpt~\cite{topoopt}: 1024 for DLRM and NCF, and 128 for BERT and VGG.

\textbf{Baselines.}
For packet-switched baselines, we use a 3-tier non-blocking Fat-tree~\cite{fattree} with top-of-rack (ToR), aggregation, and core tiers, and a $4\!:\!1$ oversubscribed version whose aggregation-to-core links provide a quarter of the bandwidth of the tiers below. We evaluate two variants of each Fat-tree, which differ in how a server's GPUs use its eight NICs. The \emph{GPU-connected} variant follows the MixNet simulator~\cite{impl_mixnet} and binds each GPU to its own NIC, treating each GPU and its NIC as a separate network node. For our 1024-GPU cluster, this yields a Fat-tree built from 16-port switches, in which each ToR switch has 8 downlinks serving a single 8-GPU server. Because no two servers share a ToR switch, all inter-server traffic, including EP traffic, must traverse the upper, potentially oversubscribed, tiers. The \emph{server-connected} variant instead treats each server as a single network node whose GPUs share all eight NICs, as in our ORN simulations, aggregating each server's eight links, and likewise the switch ports, into logical links with eight times the bandwidth. Each ToR switch then serves a rack of 4 servers, which can communicate without traversing the upper tiers. We consider the server-connected variant the more realistic deployment.

We also compare against MixNet~\cite{mixnet} and TopoOpt~\cite{topoopt}, two state-of-the-art circuit-switched designs for the scale-out network. MixNet implements hybrid packet- and circuit-switching, routing only expert-parallel traffic over the circuit-switched network and adapting circuits to match the shape of AllToAll traffic between experts. TopoOpt exclusively uses circuit switching for the scale-out network, configuring static circuits once at the beginning of the job that remain fixed throughout. Because this does not scale to large models and MoE traffic, we evaluate TopoOpt only for smaller dense DNN models. For these models, TopoOpt jointly optimizes topology and parallelization strategy, exploiting multiple NICs per node to spread collectives across multiple ring topologies. We therefore compare the ORN against MixNet and the Fat-tree baselines for MoE models, and against TopoOpt and the Fat-tree baselines for dense DNN models.

\textbf{Use of generative AI.} We used OpenAI Codex to assist with experiment code and manuscript polishing.

\subsection{Evaluation Metrics}
\label{sec:eval-metrics}

We evaluate each system by its training iteration time and its cost efficiency.

\textbf{Iteration time.} Our primary metric is the training iteration time: the wall-clock time from the start of a training iteration until all of its compute and communication tasks complete. Every iteration performs the same computation and communication, and all systems process the same work per iteration, so iteration time determines the job's steady-state training throughput.

\textbf{Cost efficiency.} To capture both cost and performance, we use cost efficiency~\cite{mixnet}, the training throughput delivered per dollar of network cost, which we model in \Cref{sec:cost-model}:
\[
\text{Cost efficiency}=\frac{\text{Training throughput}}{\text{Network cost}}.
\]
For each experiment, we normalize cost efficiency to that of the non-blocking Fat-tree, using iteration time:
\[
\text{Normalized cost efficiency}
=\frac{\text{Fat-tree iteration time}}{\text{Iteration time}}
\times\frac{\text{Fat-tree network cost}}{\text{Network cost}}.
\]
This product of the network's speed advantage and its cost advantage over the non-blocking Fat-tree gives an overall measure of cost efficiency; a value above one means the network delivers more training throughput per dollar than the non-blocking Fat-tree.

\FloatBarrier
\subsection{MoE Training Performance}
\label{sec:eval-moe}

\begin{figure*}[t]
    \begin{minipage}[t]{0.60\textwidth}
        \centering
        \includegraphics[trim=0 4pt 0 3pt,clip,width=\linewidth]{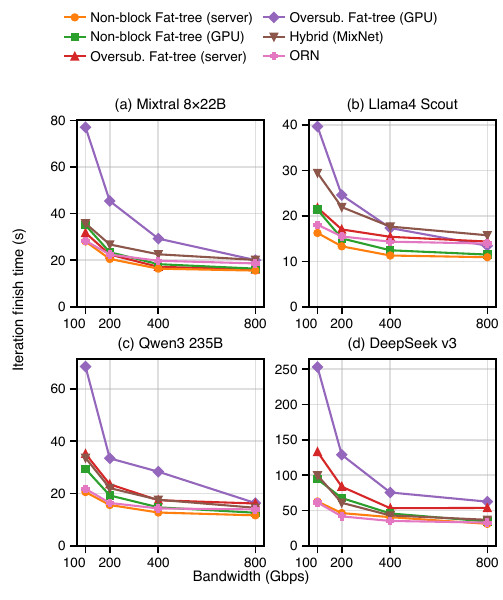}
        \caption{\it MoE training iteration times on a 128-server, 1024-GPU cluster (lower is better).}
        \label{fig:moe_perf}
    \end{minipage}\hfill
    \begin{minipage}[t]{0.376\textwidth}
        \centering
        \includegraphics[trim=0 4pt 0 3pt,clip,width=\linewidth]{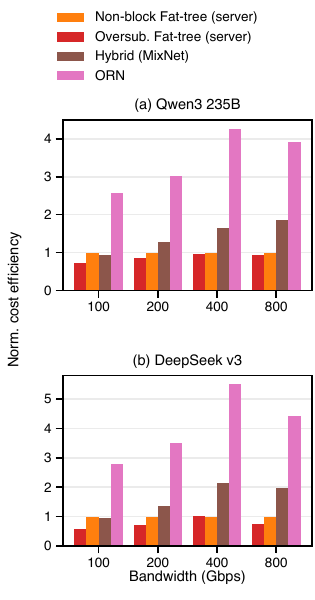}
        \caption{\it Cost efficiency for Qwen3 and DeepSeek-v3, normalized to the non-blocking Fat-tree (higher is better).}
        \label{fig:cost_eff_moe}
    \end{minipage}
\end{figure*}

\Cref{fig:moe_perf} shows iteration times for all four MoE models using the ORN, MixNet, and the Fat-tree baselines, as per-link bandwidth varies from 100 to 800~Gbps. For Mixtral-8$\times$22B, the ORN is up to 1.26$\times$ faster than MixNet across this range. It also outperforms or nearly matches the oversubscribed server-connected Fat-tree for bandwidths up to 200~Gbps. Mixtral-8$\times$22B has an EP degree of 8, the smallest of the four models, so with four servers per rack, a large fraction of its EP traffic stays within a rack. Once per-link bandwidth is high enough, the oversubscribed upper tiers no longer limit performance.

ORN outperforms MixNet for the other three models as well, by up to 1.63$\times$ for Llama4, 1.54$\times$ for Qwen3, and 1.62$\times$ for DeepSeek-v3. Its gains are largest at low link speeds, and it matches or outperforms MixNet at high link speeds. For these three models, the ORN also outperforms the oversubscribed server-connected Fat-tree for all bandwidths, by up to 1.21$\times$ for Llama4, 1.61$\times$ for Qwen3, and 2.17$\times$ for DeepSeek-v3, with the largest gains at 100~Gbps. These models have larger EP degrees (16--64), so their EP traffic places greater demands on inter-rack bandwidth, and the ORN supports this load better than MixNet's limited circuits for EP.

\subsubsection{Understanding Performance}
\label{sec:eval-moe-communication}

ORN's advantage over MixNet stems from a basic difference in how the two designs allocate bandwidth. MixNet, like other designs that dedicate circuits to particular traffic, partitions each server's bandwidth in advance: six of its eight NICs carry EP traffic over direct optical circuits between servers, and the remaining two carry all other traffic over an electrical Fat-tree. ORN instead shares all of each server's bandwidth across all collectives, which gives it two advantages: \emph{statistical multiplexing}, since any collective can use bandwidth that others leave idle, and \emph{load balancing}, since two-hop routing spreads uneven demand between server pairs across many intermediate servers rather than concentrating it on the few circuits that connect them directly. The cost of sharing is contention between concurrently active collectives, which dedicated circuits avoid. To show that the benefits outweigh this cost, we break down communication by collective for all four MoE models at 100~Gbps, where ORN's gains are largest.

We classify each communication task as an EP AllToAll exchange, a PP point-to-point transfer, or a DP AllReduce operation, omitting TP traffic, which stays within each server. For brevity, we refer to each of these, including PP's point-to-point transfers, as a collective. The \emph{active time} of a collective is the total wall-clock time during which at least one of its tasks has been issued but not completed; overlapping tasks of the same collective count once. The \emph{collective completion time} (CCT) of a task is the time between when the task is issued and when it completes. For DP, we include only transfers between servers, since DP transfers within a server use only the scale-up network. Since tasks of different collectives overlap with each other and with computation, neither metric sums to the overall iteration time.

\begin{figure}[t]
    \centering
    \includegraphics[trim=0 8pt 0 3pt,clip,width=\columnwidth]{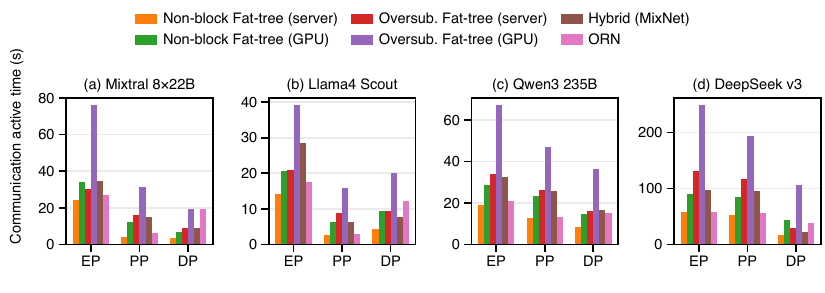}
    \caption{\it Communication activity at 100~Gbps. Each bar shows the total time during which at least one task of that collective has been issued but has not completed. Overlapping tasks of the same collective count once. EP, PP, and DP activity can overlap with each other and with computation, so the bars cannot be summed to obtain the overall iteration time.}
    \label{fig:moe_communication_activity}
\end{figure}

\begin{figure}[t]
    \centering
    \includegraphics[width=\linewidth]{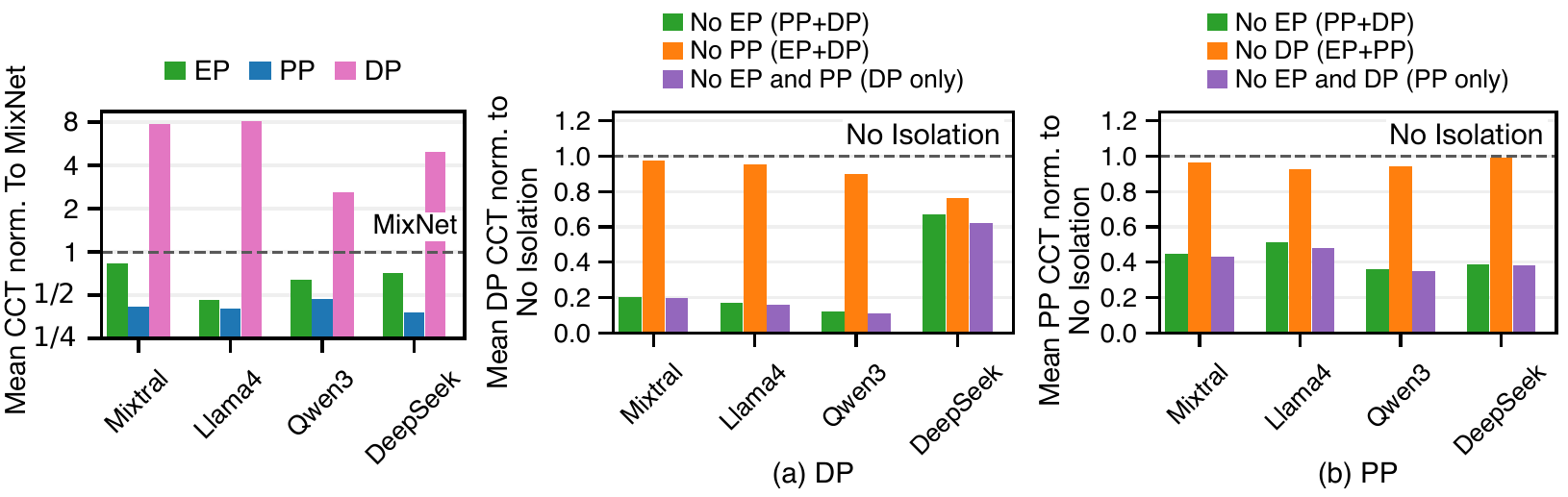}
    \caption{\it Mean collective completion times (CCTs) at 100~Gbps (lower is better). L-R: (1) ORN CCT for each collective, normalized to MixNet (dashed line); (2) DP CCT on the ORN when isolated from EP, PP, or both, normalized to its CCT without isolation (dashed line); (3) normalized PP CCT when isolated from EP, DP, or both.}
    \label{fig:moe_individual_task_latency}
    \label{fig:moe_dp_traffic_removal}
\end{figure}

\textbf{Sharing speeds up most communication.} Both advantages of sharing are visible in \Cref{fig:moe_communication_activity} and \Cref{fig:moe_individual_task_latency}~(1). EP traffic benefits from load balancing: expert demand is uneven, so MixNet's direct circuits concentrate EP traffic on a few heavily loaded circuits, while ORN spreads it across many paths. Across the four models, ORN reduces EP active time by 21--40\% relative to MixNet, and its EP tasks complete up to 2.15$\times$ faster. PP traffic benefits from statistical multiplexing: on MixNet, it shares the quarter of each server's bandwidth reserved for the electrical Fat-tree, while on ORN, it can use all eight NICs. ORN's PP tasks therefore complete 2.1--2.6$\times$ faster.

\textbf{Sharing introduces contention.} In these experiments, the effect of contention can be seen in DP traffic. DP tasks are slower on ORN than on MixNet for all four models (\Cref{fig:moe_individual_task_latency}~(1)), even though DP, like PP, has more bandwidth available on ORN. In our ORN runs, EP traffic is active during at least 96\% of DP active time across the four models, whereas on MixNet, most EP traffic is isolated on its dedicated circuits.

To confirm that contention causes this slowdown, we replay each ORN run with DP or PP isolated from one or more competing collectives, fixing every remaining task's issue time to its value in the original run (\Cref{fig:moe_dp_traffic_removal}~(2),(3)). Isolating DP and PP from EP, the dominant collective, reduces mean DP CCT by up to 88\% and mean PP CCT by up to 64\% across the four models. Isolating them from each other has a much smaller effect: isolating DP from PP reduces DP CCT by at most 10\% for Mixtral, Llama4, and Qwen3, and isolating PP from DP reduces PP CCT by at most 7\% for all four models. The impact of contention thus worsens with a larger volume of concurrent traffic. Despite this contention, sharing bandwidth allows the ORN to achieve lower overall iteration times than MixNet for every model we evaluate (\Cref{fig:moe_perf}), since the slowdown of DP occurs largely in parallel with the contending EP traffic.

\textbf{Takeaways.} ORN delivers lower iteration times than MixNet for all MoE models evaluated and nearly matches the non-blocking Fat-tree, because statistical multiplexing and load balancing speed up most communication despite occasional contention. Its advantage over the oversubscribed Fat-tree grows with network load.

\subsection{Dense DNN Training Performance}
\label{sec:eval-dnn}

\begin{figure*}[!t]
    \begin{minipage}[t]{0.60\textwidth}
        \centering
        \includegraphics[trim=0 4pt 0 3pt,clip,width=\linewidth]{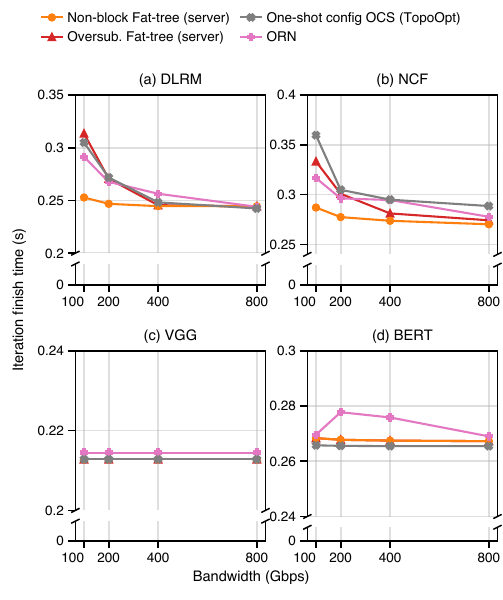}
        \caption{\it Dense DNN training iteration times on a 128-server, 1024-GPU cluster. Y axes include breaks.}
        \label{fig:dnn_perf}
    \end{minipage}\hfill
    \begin{minipage}[t]{0.376\textwidth}
        \centering
        \includegraphics[trim=0 4pt 0 3pt,clip,width=\linewidth]{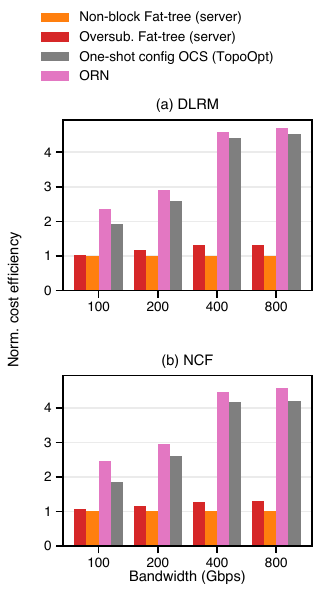}
        \caption{\it Cost efficiency for DLRM and NCF, normalized to the non-blocking Fat-tree (higher is better).}
        \label{fig:cost_eff_dnn}
    \end{minipage}
\end{figure*}

\Cref{fig:dnn_perf} compares ORN with TopoOpt and the (oversubscribed) server-connected Fat-tree across DLRM, NCF, VGG, and BERT workloads. Across all four models, ORN achieves performance comparable to both TopoOpt and the oversubscribed Fat-tree, with a margin of difference below 10\%. The limited sensitivity to bandwidth across all networks suggests that these relatively small workloads are not communication-bound at these bandwidths. In \Cref{fig:dnn_perf}(d), ORN shows a slight increase in iteration time when bandwidth grows from 100 to 200~Gbps, because FlexFlow~\cite{flexflow} generates a different parallelization strategy for each bandwidth setting.

\begin{figure*}[!t]
    \begin{minipage}[t]{0.48\textwidth}
        \centering
        \includegraphics[trim=0 4pt 0 3pt,clip,width=\linewidth]{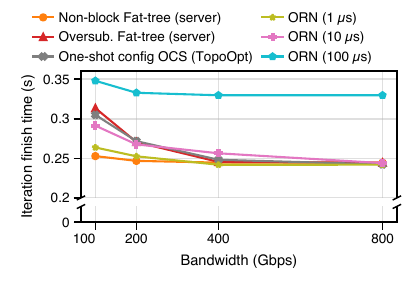}
        \caption{\it DLRM training iteration times for varying ORN reconfiguration delay. The y axis includes a break.}
        \label{fig:rdelay_dlrm}
    \end{minipage}\hfill
    \begin{minipage}[t]{0.48\textwidth}
        \centering
        \includegraphics[trim=0 4pt 0 3pt,clip,width=\linewidth]{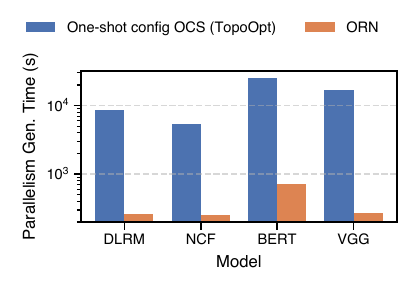}
        \caption{\it Parallelization strategy generation time for TopoOpt and ORN at 100~Gbps link bandwidth.}
        \label{fig:par_gentime}
    \end{minipage}
\end{figure*}

\textbf{Parallelization strategy generation time.} Because the ORN needs no topology co-design (\Cref{sec:design}), it also generates parallelization strategies much faster than TopoOpt, which jointly optimizes parallelism and topology over a large search space. Fixing FlexFlow's search iterations~\cite{flexflow} to 1000 for both methods, \Cref{fig:par_gentime} shows that ORN is 33$\times$, 21$\times$, 34$\times$, and 62$\times$ faster than TopoOpt for the four models.

\textbf{Takeaways.} ORN achieves performance comparable to TopoOpt across all dense DNN models and bandwidths, with an order-of-magnitude faster parallelization strategy generation. As bandwidth increases, these workloads become less communication-bound, causing the performance of different network topologies to converge.

\subsection{Cost Efficiency}
\label{sec:cost-model}

We first describe how we model the network cost of each design, and then compare the cost efficiency (\Cref{sec:eval-metrics}) of the evaluated designs.

\begin{table}[t]
\centering
\captionsetup{position=bottom}
\begin{threeparttable}
\small
\setlength{\tabcolsep}{4pt}
\begin{tabular}{c *{6}{r}}
\toprule
\textbf{Link bandwidth} &
\textbf{Transceiver} &
\textbf{NIC} &
\textbf{EPS port} &
\textbf{OCS port} &
\textbf{Patch port} &
\textbf{Rotor port} \\
\midrule
100~Gbps & 99   & 659  & 187  & 520 & 100 & 60 \\
200~Gbps & 239  & 1079 & 374  & 520 & 100 & 60 \\
400~Gbps & 659  & 1499 & 1090 & 520 & 100 & 60 \\
800~Gbps & 1399 & 2248\tnote{1} & 1400 & 520 & 100 & 60 \\
\bottomrule
\end{tabular}
\begin{tablenotes}[flushleft]
\footnotesize
\item[1] Estimated as 1.5 times the price of a 400-Gbps NIC.
\end{tablenotes}
\end{threeparttable}

\caption{\it Network component prices in USD, per unit, for varying link bandwidth. EPS: electrical packet switch; OCS: commercial optical circuit switch; patch: optical patch panel. Prices follow MixNet, TopoOpt, and Opera (RotorNet)~\cite{mixnet,topoopt,opera}.}
\label{tab:network_costs}
\end{table}

\textbf{Network cost.}
Cost differences across systems primarily come from their number of transceivers, which convert electrical signals to optical signals and vice versa~\cite{simmons2014optical}. Electrical packet switch (EPS) ports need a transceiver to terminate each fiber, while optical circuit switches, including commercial OCSes, Rotor switches, and optical patch panels, redirect light without converting it, so a circuit-switched link needs a transceiver only at the NIC. Following MixNet~\cite{mixnet}, we compute each design's network cost by accounting for NICs, transceivers, fiber runs, and switch ports. We exclude the cost of servers and GPUs, which are identical across designs. \Cref{tab:network_costs} lists unit prices for each component for different link bandwidths. Each fiber run is 500~m long at \$0.3 per meter, or \$150 per run. Every design uses one NIC per GPU, so we count each design's components per NIC.

A 3-tier non-blocking Fat-tree needs five EPS ports per NIC (two each at the ToR and aggregation tiers, one at the core) and three fiber runs, one between each pair of adjacent tiers; with a transceiver at every NIC and EPS port, it needs six transceivers per NIC. The $4\!:\!1$ oversubscribed Fat-tree provisions only a quarter of the aggregation-to-core links, reducing these counts to 3.5 EPS ports, 4.5 transceivers, and 2.25 fiber runs per NIC. The GPU- and server-connected variants have the same number of NICs and therefore the same cost. MixNet connects two of each server's eight NICs to a non-blocking Fat-tree and the remaining six to OCSes, each of which needs only one OCS port, one transceiver, and one fiber run. TopoOpt needs one transceiver, one fiber run, and two patch-panel ports per NIC, plus one $1\!\times\!2$ optical switch per NIC for its look-ahead design, at \$25 each~\cite{topoopt}. For the ORN, we use the setup from RotorNet~\cite{rotornet}, which needs one transceiver, one fiber run, and one \$60 Rotor-switch port per NIC.

\textbf{MoE models.} \Cref{fig:cost_eff_moe} compares the cost efficiency of ORN and the MoE baselines for Qwen3 and DeepSeek-v3. ORN has the highest cost efficiency in every configuration. Relative to the non-blocking Fat-tree, ORN improves cost efficiency by $2.6$--$5.5\times$. This gain comes primarily from cost: the Fat-tree is $2.7$--$4.8\times$ more expensive, while its iteration time ranges from 16\% shorter to 15\% longer than ORN's. Against MixNet, both cost and performance contribute to ORN's advantage. MixNet costs $1.77$--$2.09\times$ as much as ORN because it retains an electrical Fat-tree for PP and DP traffic alongside its optical EP fabric, and ORN completes iterations $1.05$--$1.63\times$ faster. Together, these factors improve ORN's cost efficiency by $2.1$--$2.9\times$. Against the oversubscribed Fat-tree, ORN is both $1.16$--$2.17\times$ faster and $2.2$--$3.6\times$ less expensive, improving cost efficiency by $3.5$--$5.8\times$.

ORN's cost-efficiency advantage generally grows with link bandwidth. From 100 to 800~Gbps, the price of an electrical switch port rises by nearly an order of magnitude, while commercial OCS and Rotor-switch port prices stay constant. Price increases for NICs and transceivers affect every design, but the Fat-trees and MixNet also pay for a costly electrical switching fabric.

\textbf{Dense DNN models.} \Cref{fig:cost_eff_dnn} compares the cost efficiency of ORN against the DNN baselines using the same metric and normalization. ORN improves cost efficiency by $1.04$--$1.33\times$ over TopoOpt and by $2.3$--$4.7\times$ over the non-blocking Fat-tree. The gap from TopoOpt is smaller because both designs avoid an electrical switching fabric: their iteration times differ by less than 14\%, and TopoOpt's modeled network cost is only $1.04$--$1.17\times$ higher. Nevertheless, ORN achieves the higher cost efficiency without TopoOpt's workload-specific topology search; the metric does not include that search time, which is 21--62$\times$ longer than ORN's search over parallelization strategies alone (\Cref{fig:par_gentime}).

\textbf{Takeaways.} The ORN shows a significant cost-efficiency advantage over the baselines for both MoE and dense DNN models, by delivering competitive or shorter iteration times with an all-optical fabric whose cost scales better with bandwidth.

\subsection{Impact of Reconfiguration Delay}
\label{sec:eval-moe-rdelay}

\begin{figure*}[!t]
    \begin{minipage}[t]{0.60\textwidth}
        \vspace{0pt}
        \centering
        \includegraphics[trim=0 4pt 0 3pt,clip,width=\linewidth]{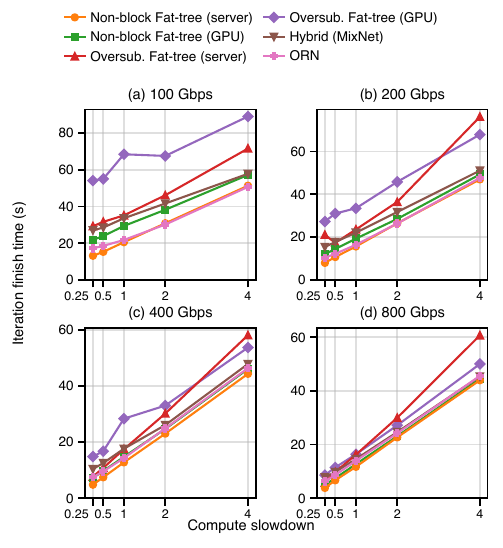}
        \caption{\it Qwen3 235B training iteration times for different compute slowdown factors.}
        \label{fig:comp_slowdown}
    \end{minipage}\hfill
    \begin{minipage}[t]{0.376\textwidth}
        \vspace{0pt}
        \centering
        \includegraphics[trim=0 4pt 0 3pt,clip,width=\linewidth]{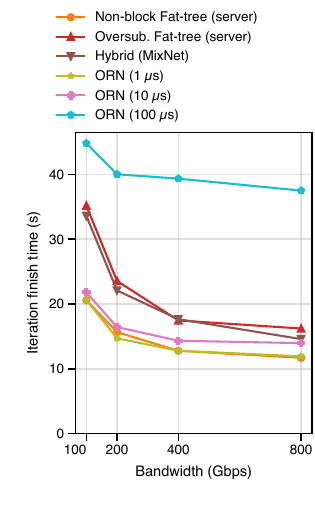}
        \caption{\it Qwen3 235B training iteration times for varying ORN reconfiguration delay.}
        \label{fig:rdelay_moe}
    \end{minipage}
\end{figure*}

We next evaluate ORN reconfiguration delays of 1, 10, 100, and 1000\,$\mu$s, corresponding to average timeslot start intervals of 1.375, 13.75, 137.5, and 1375\,$\mu$s, respectively.

\textbf{MoE models.} \Cref{fig:rdelay_moe} shows the iteration time of ORN for Qwen3 compared with MixNet and the Fat-tree baselines under different reconfiguration delays. We omit the 1000\,$\mu$s configuration from the figure for readability, as ORN then completes an iteration in approximately 281--291~s. ORN achieves its best performance with a reconfiguration delay of 1\,$\mu$s. Increasing the delay from 10\,$\mu$s to 100\,$\mu$s increases iteration time by 2.06--2.75$\times$, depending on link bandwidth. At 1~ms, iteration time is more than an order of magnitude longer than on the non-blocking Fat-tree.

\textbf{Dense DNN models.} \Cref{fig:rdelay_dlrm} compares ORN with TopoOpt and the Fat-tree baselines for DLRM, using the same reconfiguration delays. We again omit the 1000\,$\mu$s configuration, whose iteration time is approximately 1.4--1.6~s. ORN again achieves its best performance with a reconfiguration delay of 1\,$\mu$s, and increasing the delay to 100\,$\mu$s results in a slowdown of nearly 1.4$\times$ relative to the other configurations.

\textbf{Takeaways.} The single round-robin ORN performs best with a reconfiguration delay of 10\,$\mu$s or less, which is supported by RotorNet~\cite{impl_rotornet}. Lower delays yield even better performance.

\subsection{Impact of Compute-Communication Ratio}
\label{sec:eval-comp-ratio}

AI training workloads span a wide range of models and GPU architectures, resulting in substantially different compute-to-communication ratios. To evaluate the robustness of ORN under such variability, we use the Qwen3 model and multiply the execution time of each compute task by different slowdown factors. \Cref{fig:comp_slowdown} shows that ORN outperforms MixNet in 19 of 20 configurations, reaching a 1.57$\times$ speedup at 100~Gbps with a 0.25 compute slowdown factor. At 800~Gbps with factor 4, ORN's iteration time is 0.5\% longer. ORN also outperforms both oversubscribed Fat-tree variants in 19 of 20 configurations; at 800~Gbps with factor 0.25, its iteration time is 8.5\% longer than the server-connected variant.

Among the baselines, the oversubscribed GPU-connected Fat-tree outperforms the server-connected variant as the compute slowdown factor increases at 200~Gbps and above (\Cref{fig:comp_slowdown}(b)--(d)). Once the network is no longer saturated, communication performance is dominated by latency and queueing rather than bandwidth, and the GPU-connected variant benefits from more logical ports and path choices for every source-destination pair. Changing the compute slowdown factor also shifts the start times of communication tasks, altering contention; this causes the slight dip for the oversubscribed server-connected Fat-tree at 200~Gbps from factor 0.25 to 0.5 (\Cref{fig:comp_slowdown}(b)).

\textbf{Takeaways.} ORN's advantage is strongest when training is bandwidth-limited and dominated by communication. In computation-dominated regimes, ORN still achieves a performance advantage, but the relative difference between all network configurations is reduced.

\subsection{Failure Handling}
\label{sec:eval-failures}

\begin{figure}[t]
    \centering
    \includegraphics[width=\columnwidth]{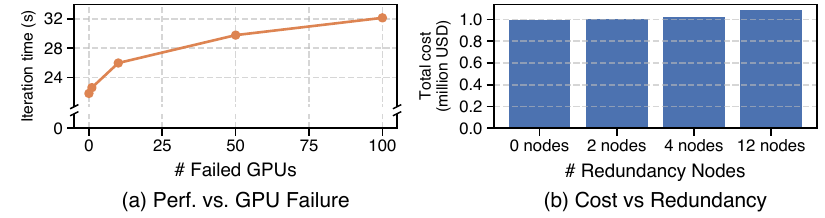}
    \caption{\it Failure performance and redundancy cost analysis. Panel (a) uses a y-axis break.}
    \label{fig:fail}
\end{figure}

We evaluate the steady-state traffic overhead of our failure handling (\Cref{sec:design-failure}) when a remapped GPU loses NVSwitch connectivity to its original server, replacing affected intra-server transfers, including TP traffic, with traffic sent through the ORN. We do not model recovery downtime or the placement of backup GPUs, and separately account for the network cost of redundant servers.

\Cref{fig:fail}(a) shows the iteration time for Qwen3 235B with 100~Gbps links as the number of failed GPUs increases. We select failed GPUs uniformly at random with a fixed seed, so the failed sets are nested. Relative to the 21.82-second no-failure run, iteration time increases by 3.6\% with one failed GPU, 19.1\% with 10, 36.6\% with 50, and 47.4\% with 100. These results measure the cost of routing formerly local traffic through the shared network.

\Cref{fig:fail}(b) reports the cost increase from provisioning redundant servers with 100~Gbps links, assuming 8 GPUs per server. The network cost increases by 1.5\% with 2 redundant servers, 3.1\% with 4, and 9.4\% with 12. Because the cost of a RotorNet-style ORN scales approximately linearly with cluster size, adding a modest number of redundant servers incurs limited additional cost.

\textbf{Takeaways.} Provisioning redundant servers adds little network cost, but the loss of scale-up connectivity after failures imposes a larger performance penalty.

\section{Performance Model}
\label{sec:model}

Our evaluation shows that the ORN benefits from statistical multiplexing and load balancing but suffers contention on its shared fabric (\Cref{sec:eval-moe-communication}), and that iteration time grows with reconfiguration delay (\Cref{sec:eval-moe-rdelay}). To explain these results, we develop a simple analytical model of AI workload performance on the single round-robin ORN.

Consider an ORN of $N$ nodes, each with egress bandwidth $B$, so that $\beta = 1/B$ is the time to transmit one byte, and with propagation delay $d$ between any pair of nodes. The network uses a round-robin circuit schedule with fixed timeslots of length $t$; during each timeslot, each node sends a cell with a payload of $p$ bytes to its current neighbor. As described in \Cref{sec:design}, every message is routed with two-hop VLB: the source sends it over its next available circuit to a random intermediate node, which relays it to the destination on the second hop.

We model collective completion times (CCTs) using the alpha-beta cost model prevalent in the HPC literature~\cite{alphabeta}, in which the alpha ($\alpha$) term is the constant time required to initiate a message transfer, and the beta ($\beta$) term is the transmission time, the product of inverse bandwidth and payload length. We first consider only the delays intrinsic to the circuit schedule and routing, for a single collective in isolation, and then extend the model to account for contention between concurrent collectives. Consider a collective group of $n$ nodes, such as a TP, EP, DP, or PP group; we also treat point-to-point transfers as a type of collective. Let $r$ be the minimum number of rounds needed for the collective, and $D$ the minimum number of bytes that each participating node must send and receive to complete it, independent of the network~\cite{rabenseifner}. For a message of size $M$, an AllReduce needs $r=2$ rounds and $D=2\,\tfrac{n-1}{n}M$; ReduceScatter and AllGather need $r=1$ and $D=\tfrac{n-1}{n}M$; and AllToAll and point-to-point transfers need $r=1$ and $D=M$.

\textbf{Latency Term (effect of $\alpha$).}
Because the first hop does not wait for a specific circuit, it contributes only the propagation delay $d$. Once the message reaches the intermediate node, however, it must wait for the circuit to its destination, which may take up to $N-1$ timeslots, a full cycle of the schedule. Including propagation delay on the second hop, the total $\alpha$ term assuming no queueing is $(N-1)\,t + 2d$. This is the one-time cost of initiating any transfer, incurred in every round of a collective. The $\alpha$ term scales linearly with the network size and the timeslot length $t$, which is set by the reconfiguration delay. In our 128-server cluster, a full cycle takes about $1.75$\,ms at our default $13.75\,\mu$s timeslot interval, but $17.5$\,ms at $137.5\,\mu$s, explaining why iteration time grows sharply with reconfiguration delay (\Cref{sec:eval-moe-rdelay}).

\textbf{Throughput Term (effect of $\beta$).}
Relaying traffic inflates the load each node must transmit beyond its own outgoing traffic. Let $A$ be the number of nodes actively sourcing traffic at a given time. Since intermediate nodes are chosen uniformly at random, each node relays a uniform share of the total traffic injected into the network, so it must transmit a relay share of $\tfrac{A}{N}D$ in addition to its own outgoing traffic $D$. The completion time $T$ of a collective under two-hop VLB is therefore:
\begin{equation}
  T \;=\; r\,\alpha \;+\; D\!\left(1 + \frac{A}{N}\right)\!\beta .
  \label{eq:vlb}
\end{equation}
The multiplier $\bigl(1 + \tfrac{A}{N}\bigr)$ is the \emph{relay tax}. For an isolated collective with the rest of the network idle ($A=n$), the tax approaches $1$ for small groups, since the relay load amortizes over many idle nodes. When every node concurrently performs the same collective with its own group, such as when all DP groups perform an AllReduce at the same time ($A=N$), the tax is a flat~$2$, independent of group size.

Importantly, the relay tax depends only on each node's total outgoing volume $D$, not on how that volume is distributed across destinations. Even a highly skewed EP AllToAll is therefore spread evenly across all intermediate nodes, at most doubling its transmission time. In contrast, sending this traffic over dedicated circuits between server pairs, as in MixNet, is bottlenecked by the most heavily loaded circuits. This explains why ORN completes EP tasks faster than MixNet despite the relay tax (\Cref{sec:eval-moe-communication}).

\begin{figure}[t]
\centering
\begin{tabular}{cc}
\includegraphics[width=0.32\linewidth]{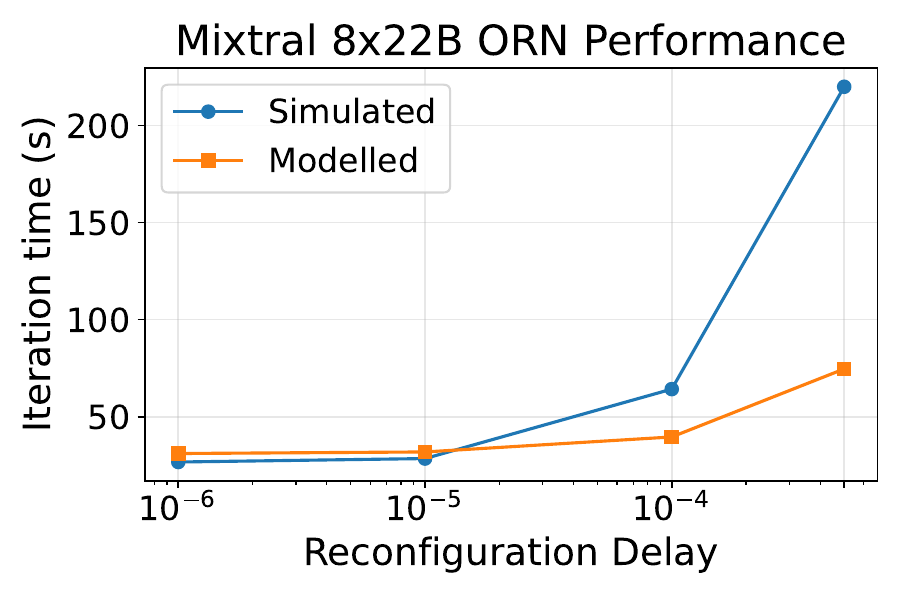}
& \raisebox{0.01\height}{\includegraphics[width=0.38\linewidth]{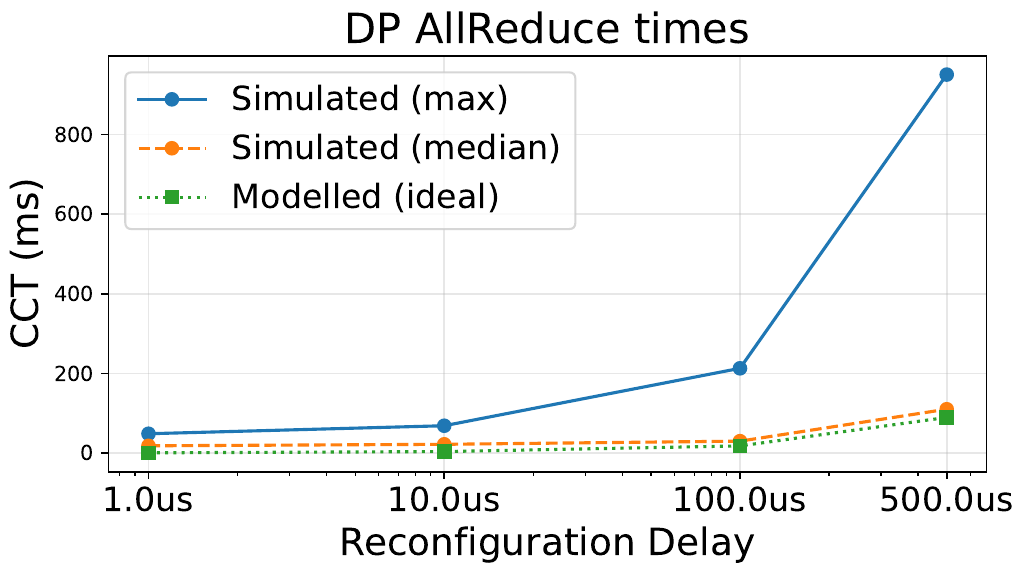}} \\
\multicolumn{2}{c}{\includegraphics[width=0.7\linewidth]{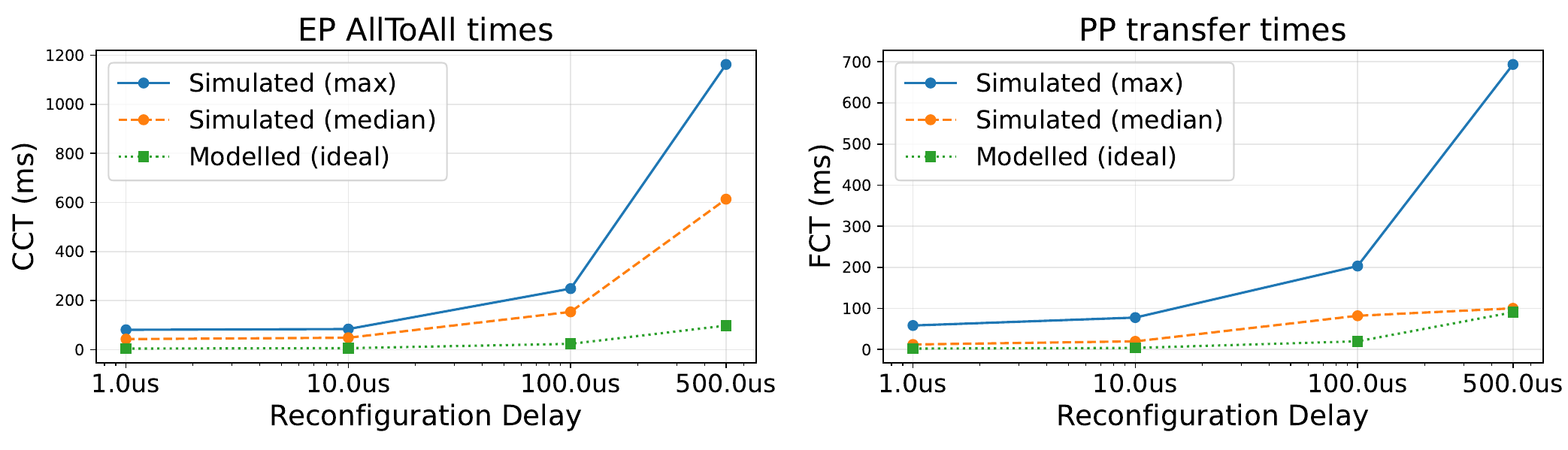}}
\end{tabular}
\caption{\it
Modeled versus simulated performance for Mixtral-8$\times$22B training for various reconfiguration delay values. The top left graph compares total iteration time, and the remaining graphs compare modeled completion times to the simulated maximum and median times for different collectives and transfers.}
\label{fig:perf_model_graphs}
\end{figure}

\Cref{fig:perf_model_graphs} compares completion times modeled with ideal-case alpha and beta terms to simulated completion times for Mixtral-8$\times$22B training over various reconfiguration delays, for both the total iteration time and individual collectives. Performance follows the predicted trends, and the median times are close to the modeled time. In practice, many collectives overlap in time, inflating completion times.

\textbf{Effects of Contention.}
Collectives in a training job can be classified by the parallelization dimension they serve, as in \Cref{sec:eval-moe-communication}. We model contention between concurrent collectives of different types through the number of active source-destination pairs, or \emph{flows}, at a given time. Since our congestion control serves relay traffic first and a node's own flows in round-robin order (\Cref{sec:design}), we approximate each node's egress bandwidth as divided evenly among the flows it sources and relays. This holds when no destination is oversubscribed, as for our ring-based collectives and evenly spread AllToAll transfers; heavily loaded receivers replenish tokens slowly, which can reduce the bandwidth share of their flows. Let $f$ be the expected number of active flows sourced by each node. Under uniform VLB, each node sprays traffic across all possible intermediate nodes, so the expected number of flows relayed by any node is also $f$. Each node's egress bandwidth therefore supports $2f$ flows, and the throughput available to each flow is $\frac{B}{2f}$.
Because parallelization dimensions are orthogonal, collective groups for different dimensions are disjoint, and collectives of different types never share source-destination pairs. A collective that induces $f'$ flows on each participating node thus attains a node-level throughput of $\tfrac{f'}{2f}\,B$. For a collective with per-node traffic volume $D$, the completion time is therefore:
\begin{equation}
  T \;=\; r\,\alpha \;+\; \frac{2f}{f'}\,D\,\beta .
  \label{eq:flowtime}
\end{equation}
This reproduces the earlier limits: when every node performs the same collective, $f'=f$ and the relay tax is $2\times$, while the fraction of each node's outgoing bandwidth devoted to its locally sourced (delivered) traffic can never exceed $1/2$.

\Cref{eq:flowtime} is optimistic, since it uses the average number of concurrent flows: completion time grows faster than linearly as a node approaches saturation, so periods of peak load slow a collective down more than periods of low load speed it up~\cite{kleinrock1975queueing}. This matters most for short collectives that arrive during peak load. The model also omits queueing delay for short transfers: when several flows converge on one destination, cells queue at intermediate nodes, and each cell ahead in the queue adds a full schedule cycle to a cell's latency, effectively inflating the latency term.

This reasoning explains the contention between collectives observed in MoE training (\Cref{sec:eval-moe-communication}): at each node, the ring-based AllReduce for DP induces a single flow, whereas the EP AllToAll induces as many flows as the EP group size. Because DP receives only its bandwidth share of $1/f$ when overlapping with EP, its completion time grows by up to 8$\times$ compared to its completion time in isolation.

\section{A Hybrid Circuit Schedule}
\label{sec:hybrid-design}

The SRRD evaluated in \Cref{sec:eval} serves all traffic with one schedule and VLB routing. This statistically multiplexes each node's bandwidth across its collective groups for different parallelization dimensions, but when several collectives are active at once, the relay tax (\Cref{sec:model}) reduces throughput, and queueing at intermediate nodes increases latency. At the opposite extreme, routing every collective directly eliminates both overheads. Since each node participates in one collective group per dimension, this means splitting a node's bandwidth into a fixed share per dimension, each served by its own \emph{sub-schedule}, at the cost of statistical multiplexing: each dimension is confined to its share, even while the remaining bandwidth goes unused. We explore the design space between these endpoints with a \emph{hybrid} circuit schedule, in which some dimensions get dedicated bandwidth while the rest share a single multiplexed sub-schedule.

\textbf{Partitions and sub-schedules.} A \emph{partition} is a subset of a training job's parallelization dimensions, such that every dimension belongs to exactly one partition. Traffic on a partition's dimensions is served exclusively by that partition's sub-schedule, and each node splits its bandwidth across the sub-schedules of all partitions. To build a partition's sub-schedule, we merge each node's collective groups for all of the partition's dimensions into a single group, whose nodes connect using one of four sub-schedules: direct-routed SRRD, SRRD with VLB, a unidirectional ring, or a bidirectional ring. A partition that combines multiple dimensions has no shared neighbors across its members, so it requires SRRD with VLB. For a partition dedicated to a single dimension, we choose based on that dimension's collectives. A ring schedule, in which each node has one or two neighbors, suits the permutation traffic of PP and of ring algorithms (\Cref{sec:design}). Direct-routed SRRD suits collectives with a uniform all-to-all pattern, such as EP AllToAll, or fully connected algorithms for collectives such as AllReduce~\cite{fully_connected_ar}, in which every node exchanges a $1/n$ chunk of its buffer directly with every peer. For example, for the Llama4 Scout configuration in \Cref{tab:moe_configs}, a hybrid schedule might place PP in its own partition on a bidirectional ring, and place DP and EP together on SRRD with VLB, so that they benefit from statistical multiplexing whenever they do not fully overlap.

\textbf{Bandwidth allocation.} Each node splits its bandwidth across partitions by a fraction $b_p$ per partition $p$, with $\sum_p b_p = 1$. Because the collective algorithm and schedule for each dimension are fixed throughout training, we set $b_p$ to the fraction of a node's outgoing traffic per iteration that is contributed by partition $p$'s dimensions.

\begin{wrapfigure}{r}{0.4\linewidth}
    \vspace{-1.2em}
    \centering
    \includegraphics[width=\linewidth]{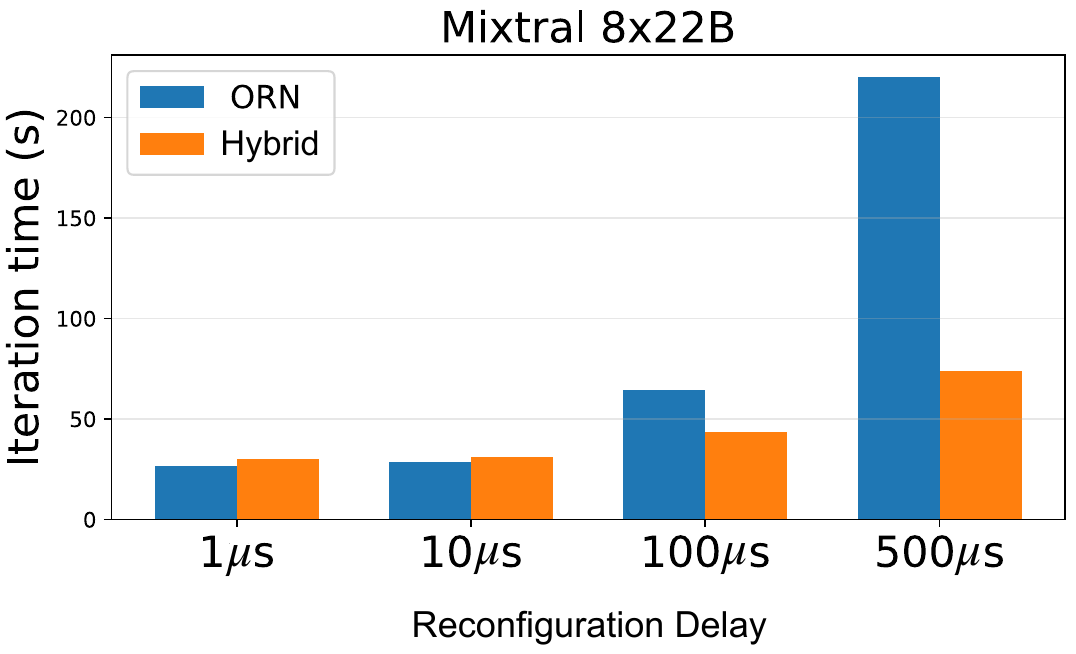}
    \vspace{-1.8em}
    \caption{\it Mixtral-8$\times$22B iteration times with the ORN and the hybrid design for varying reconfiguration delay.}
    \label{fig:hybrid_results}
    \vspace{-1em}
\end{wrapfigure}

\textbf{Preliminary results.} \Cref{fig:hybrid_results} compares Mixtral-8$\times$22B iteration times with the ORN (SRRD with VLB) and the hybrid design. For reconfiguration delays up to 100\,$\mu$s, the hybrid design places EP on its own direct-routed SRRD sub-schedule and serves all other traffic with SRRD with VLB; at 500\,$\mu$s, it instead separates out PP on a bidirectional ring. The hybrid design completes an iteration roughly 1.5$\times$ faster than the ORN at 100\,$\mu$s and 3$\times$ faster at 500\,$\mu$s. Each dedicated sub-schedule connects a node to fewer neighbors, so traffic waits for a shorter cycle before its circuit is available, shrinking the latency term that grows with reconfiguration delay (\Cref{sec:model}); direct routing also avoids the relay tax. However, at 1 and 10\,$\mu$s, where the ORN's cycle is already short, the hybrid design is about 10\% slower, since splitting bandwidth gives up some of the ORN's statistical multiplexing.

\textbf{Takeaways.} A hybrid schedule extends the range of reconfiguration delays that circuit-switched networks can tolerate for AI training, but the simple ORN remains slightly faster when reconfiguration is fast. Since neither dominates, choosing a design requires estimating performance across hybrid designs, which include the ORN itself as a single partition served by SRRD with VLB; extending our performance model to do so is future work.

\section{Related Works}
\looseness=-1

\textbf{Production network designs for AI training.} 
Industry systems have explored various approaches to optimize large-scale distributed AI training. ByteDance's MegaScale~\cite{megascale} builds a Clos-like network connecting over 10{,}000 GPUs. NVIDIA proposes rail-optimized topologies to reduce collective communication overheads~\cite{rail_optimized}, as well as the NVL72 system, which integrates 72 GPUs within a single rack using NVLink and NVSwitch for high intra-rack bandwidth~\cite{nvl72}. Jupiter-Evolving~\cite{jupiter-evolving} describes the evolution of Google's Jupiter cluster from a Clos network to a direct-connect architecture using optical circuit switches.

\textbf{Reconfigurable networks.} 
A large body of work has explored the use of reconfigurable interconnects in datacenters to reduce cost and improve performance. Early designs like Helios~\cite{helios} and c-Through~\cite{c-through} combine electrical packet switches with 3D MEMS-based optical circuit switches to support long flows on dedicated circuits.
Mordia~\cite{mordia} uses a wavelength-selective circuit switch with microsecond-scale reconfiguration time and attempts to detect flows at this timescale. FireFly~\cite{firefly} proposes a reconfigurable wireless datacenter network that uses steerable free-space optical links for high-bandwidth inter-rack connectivity. Numerous other reconfigurable network designs have also been proposed~\cite{reconfig1,reconfig3,reconfig4,reconfig5,reconfig6,reconfig7}.

For AI training workloads, TopoOpt~\cite{topoopt} jointly optimizes network topology and parallelization strategy offline, while MixNet~\cite{mixnet} combines packet and circuit switching to accelerate MoE training. Zhao et al.~\cite{uw} co-optimize data-parallel scheduling and topology, but their approach is limited to data parallelism. Google's TPU v4 cluster adopts a torus topology and uses OCSes for inter-pod connectivity, enabling job-specific torus allocations~\cite{tpuv4}. Another work~\cite{picosecond-ocs} proposes a fast-tunable, graphene-based AWGR optical switch tailored for AI training workloads, enabling picosecond-level reconfiguration and efficient handling of dynamic traffic patterns in distributed training.


\looseness=-1
\textbf{Traffic-oblivious reconfigurable networks.} 
Oblivious reconfigurable networks (ORNs)
have been studied largely in the context of general-purpose datacenter networks, where traffic is unpredictable. ORNs provide uniform all-to-all connectivity to support diverse workloads in these settings. RotorNet~\cite{rotornet, impl_rotornet} is a circuit-switched network design that addresses the deployment challenges of optical circuit switches by using rotor switches built from commodity components, achieving 7$\mu$s reconfiguration delay. Opera~\cite{opera} builds on RotorNet with a semi-oblivious routing policy that sends short flows over multiple hops while scheduling long flows when direct connections are available. Sirius~\cite{sirius} further demonstrates reconfiguration delay under 10\,ns using tunable lasers and passive wavelength gratings, approximating the performance of a non-blocking EPS network at lower power. Shoal~\cite{shoal} proposes an intra-rack ORN architecture using fast electronic circuit switches to scale to hundreds of nodes. Shale~\cite{shale} generalizes the round-robin schedule across multiple dimensions to achieve various points along the pareto-optimal latency-throughput tradeoff \cite{stoc2022}.


\section{Conclusion}
\looseness=-1
We present the first comprehensive evaluation of oblivious reconfigurable networks (ORNs) for modern AI training workloads.
With a microsecond-scale reconfiguration delay consistent with demonstrated hardware, a simple round-robin ORN achieves comparable or better performance than state-of-the-art network designs optimized for AI workloads, for both dense DNNs and large Mixture-of-Experts models, and consistently higher cost efficiency than both demand-aware circuit-switched and packet-switched designs.
Our performance model explains these results: two-hop load balancing absorbs skewed traffic, at the cost of relay overhead and contention on a shared fabric. A hybrid schedule trades some of this multiplexing for tolerance of higher reconfiguration delays.
Together, these results show that ORNs deliver the cost efficiency of circuit switching for AI training without requiring any workload-specific optimization.

\clearpage
\bibliographystyle{ACM-Reference-Format}
\bibliography{biblio}

\end{document}